\documentclass[
amsmath,amssymb,
pre,
twocolumn
]{revtex4-2}

\usepackage{graphicx}
\usepackage{braket}
\usepackage{natbib}
\usepackage{hyperref}
\hypersetup{colorlinks=true, linkcolor=blue, citecolor=blue, urlcolor=blue}
\usepackage{CJK}

\newcommand{\avg}[1]{\langle#1\rangle}

\begin{document}

\begin{CJK}{UTF8}{bkai}
\title{Hunter-induced criticality in the model of pushy birds}

\author{Xiao-Kan Guo~(郭肖侃)}
 \email{kankuohsiao@whu.edu.cn}
\affiliation{School of Mathematics \& Physics, Yancheng Institute of Technology, Yancheng 224051, Jiangsu, China}
\date{\today}

\begin{abstract}
We study the pushy-bird model of Krapivsky and Redner under a global stochastic
resetting that empties the wire at a constant rate and represents a hunter that
scares the whole flock. Because the empty configuration is a fixed point of the
reset map, the process is regenerative and every stationary observable is a
Laplace average of the no-reset transient, which makes the model exactly
solvable despite its strongly interacting dynamics. We obtain closed expressions
for the density, the gap distribution, the event statistics, the autocorrelation of the density, and the long-range correlations. Any nonzero
resetting rate turns the factorial gap distribution of the pushy-bird steady
state into an algebraic one, and the second moment of the gap distribution then
diverges logarithmically, so the hunter drives the gap distribution to a critical
line while the density and the correlations stay finite.
The exponent is universal for any reset-time distribution with a finite mean,
and the amplitude is fixed by the mean alone, while a divergent mean produces an
aging phase with a continuously tunable exponent. Global resetting also
generates long-range correlations, whose connected part is exactly the variance
of the stationary density at every distance. A protocol that returns the wire to a configuration from its
own past leaves the stationary state unchanged and only slows the relaxation,
whereas a nested chain of hunters yields a discrete family of exponents that no
protocol emptying a single wire can produce. 
\end{abstract}


\maketitle
\end{CJK}

\section{Introduction}

The pushy-bird (PB) model was introduced by Krapivsky and Redner as a minimal
nonequilibrium model of competing adsorption and desorption \cite{KR22}. Birds
land one by one on the empty sites of a wire and rest where they land. Whenever
a newly arriving bird lands within a fixed distance of resting birds, the latter
immediately fly away, while the newcomer stays. Since a bird is never adjacent
to another one, the rule generates a local exclusion that is continually
renewed by the arrivals. Despite its simplicity the model has a nontrivial
steady state. On a one-dimensional lattice with range $b=1$ the density is
$\rho=1/3$, the distribution of gaps between neighbouring birds decays
factorially, and the pair correlations appear to vanish beyond the second
neighbour \cite{KR22}. The model is a close relative of random sequential
adsorption \cite{Flory39,RSA} and of the R\'enyi car-parking problem
\cite{Renyi58}, and it has been discussed as a lattice counterpart of the
intermittent avalanche dynamics of forest-fire models \cite{BTW87,DS92,KR22}.
The kinetics of adsorption and desorption that underlies the model are reviewed
in Ref.~\cite{KRbook}.

In this paper we add a hunter to the PB model. At rate $r$ the hunter scares away all the birds at once, and the flock then regrows from the
empty wire.
The hunter is a particular case of stochastic resetting
\cite{EM11,EMS20,BMR13,GJ22}, which has become a standard tool for the control
of fluctuations in nonequilibrium systems. In its simplest form a single
particle is returned to a fixed point at a constant rate, which produces a
nonequilibrium stationary state and can optimise first-passage times
\cite{EM11,EM11opt,PR17}. The idea has been extended to non-Poissonian and
time-dependent protocols \cite{PKE16}, to interacting many-body systems, where
the common resetting generates correlations that independent particles lack
\cite{BK19,PPZ21,NG23,Bre24}, and to partial resetting \cite{EMS20}. In most of
these studies the reset target is a typical configuration of the unperturbed
dynamics, often a single point of the configuration space. The hunter differs
from them in one respect, and that difference organizes the whole paper. Its
target is the empty wire, which is a fixed point of the dynamics but not a
typical configuration of the steady state. Namely, every hunt
restarts the process from the same state,  which makes the process regenerative, so that every
stationary average is a Laplace transform of the no-reset transient. A hunt
removes voids but never creates them, so the void hierarchy of Ref.~\cite{KR22}
remains closed and merely acquires a shift of all its decay rates by $r$. Moreover,
the hunter acts on the whole wire at once, so the density is a deterministic
function of the time elapsed since the last hunt, which is why the statistics of
the density are simpler than those of the voids.

We also consider two other choices of the target. The first is a configuration that is typical of the steady state, which is when a
flock returns to an arrangement that it used before. This corresponds to the stochastic resetting with memory \cite{Boyer14}.
The second target belongs to another system, namely the wire below in a stack of wires. This structure is actually the nested stochastic resetting \cite{ABB25}.

Our main results are the following. (i) The model is solved exactly. The
stationary density, the closed recursion relation for the gap distribution together with
its generating function, the autocorrelation of the density, the statistics of
the scares, and the long-range correlations all follow from the renewal
structure. The connected correlations are obtained exactly at every distance,
and the density reduces to the value conjectured in Ref.~\cite{KR22} when the
hunter is absent. (ii) Any nonzero resetting rate turns the factorial
gap distribution of the pushy-bird steady state into an algebraic one. Its
exponent is 3 and does not depend on the rate, while its amplitude is
proportional to it, so the hunter drives the gap distribution to a critical
line, whose numerical signature is a second moment that diverges
logarithmically with the system size. (iii) The exponent is universal in the
timing. Any distribution of the times between hunts with a finite mean gives the
same exponent, with an amplitude fixed by the mean alone, while a divergent mean
replaces the stationary state by an aging phase whose exponent is continuously
tunable. (iv) The other two kinds of target are also solvable. A nested stack of
wires raises the exponent by one at every level, and no hunter that merely
empties a single wire can produce that shift, while a flock that returns to an
arrangement from its own past keeps the reset-free stationary state and only
slows its relaxation.

The paper is organised as follows. Section~\ref{sec:model} defines the model and
establishes the renewal structure. Section~\ref{sec:global} contains the exact
solution for Poissonian resetting. Section~\ref{sec:general} treats general
reset-time distributions, the aging phase and the memory protocol.
Section~\ref{sec:nested} considers nested hunters, and
Sec.~\ref{sec:discussion} summarises the results and discusses open questions.
The appendices contain the derivations and the details of the numerical
method.

\section{Model and renewal structure}\label{sec:model}

\subsection{Definition of the model}

We consider a one-dimensional lattice of $L$ sites with periodic boundary
conditions. Each empty site hosts a landing attempt at rate $1$. When a bird
lands at site $x$, every bird within distance $b$ of $x$ immediately flies away,
while the newcomer stays. Consequently no two birds are closer than $b+1$. We
denote by $n_i\in\{0,1\}$ the occupancy indicator. 
The occupancy density is
\begin{equation}
\rho=\frac{1}{L}\sum_i\avg{n_i},
\label{eq:rhodef}
\end{equation}
and the mean number of birds is \begin{equation}N=\sum_i\avg{n_i}=\rho L.\end{equation} Throughout the paper the
angle brackets denote an average over the stochastic dynamics, that is over many
independent realisations of the landing and hunting events. In the stationary
state this ensemble average coincides with the time average of a single long
realisation, and by translation invariance $\avg{n_i}$ does not depend on $i$.

A void of length $k$ is a maximal empty interval of $k$ sites bounded by
occupied sites,
\begin{equation}
\bullet\,\underbrace{\circ\cdots\circ}_{k}\,\bullet ,
\label{eq:void}
\end{equation}
where the sites adjacent to the two bounding birds are empty as well. For
$b=1$ this requires $k\ge1$, and for general $b$ it requires $k\ge b$. Let
$V_k$ be the number of $k$-voids per lattice site, that is the probability that a
given site is the left end of a $k$-void,
$V_k=\avg{n_0(1-n_1)\cdots(1-n_k)n_{k+1}}$. We call the family $V_k$ the void
densities and the normalised ratio $V_k/\rho$ the gap distribution, so that
$V_k/\rho$ is the probability that a randomly chosen void has length $k$. It is
also convenient to introduce the cumulative block probability
\begin{equation}
F_k\equiv\sum_{j\ge k}V_j ,
\label{eq:Fdef}
\end{equation}
which is the probability that a given site is occupied and the next $k$ sites are
empty. The void densities obey the sum rules
\begin{align}
&V_0=\cdots=V_{b-1}=0,\qquad
\sum_{k\ge0}V_k=\rho,\nonumber\\
&\sum_{k\ge0}(k+1)V_k=1-p_0 ,
\label{eq:sumrules}
\end{align}
where $p_0$ is the probability that the wire is empty. The first identity
states that voids shorter than $b$ cannot occur. The second one uses the
one-to-one correspondence between voids and the birds at their right ends. The
third one counts the $k$ empty sites of a $k$-void together with the bird at its
right end, so that the void-and-bird blocks tile the lattice. In the
thermodynamic limit $p_0\to0$ exponentially in $L$ and the last identity becomes
$\sum_k(k+1)V_k=1$.

Throughout the paper we use the block probability
\begin{equation}
\begin{split}
F_k&=\mathrm{Prob}\bigl(n_0=1,\; n_1=\cdots=n_k=0\bigr)\\
&=\avg{n_0(1-n_1)\cdots(1-n_k)},
\end{split}
\label{eq:Fprob}
\end{equation}
which coincides with Eq.~\eqref{eq:Fdef} because a given site is occupied and
followed by $k$ empty sites if and only if it is the left end of a void of
length $j\ge k$. Consequently $V_k=F_k-F_{k+1}$ and $F_k=\rho_r$ for $k\le b$.
Equation~\eqref{eq:Fprob} is the natural variable for the derivation of the void
hierarchy later.

The hunter acts as follows. At rate $r$, {\it Poissonian} in time, all birds are
removed simultaneously, so the configuration is reset to the empty one,
$\sigma\mapsto\varnothing$.

\begin{figure*}[t]
\includegraphics[width=\textwidth]{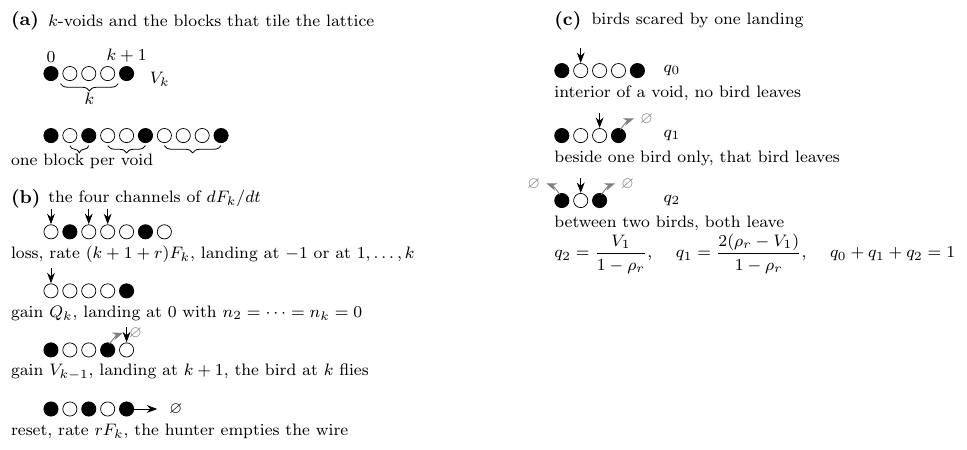}
\caption{\label{fig:scheme}Local configurations and the elementary events.
(a) A $k$-void with its two bounding birds, Eq.~\eqref{eq:void}, and three
voids of lengths one, two and three, each shown together with the bird at its
right end. Every void and that bird form one block, and the blocks tile the
lattice. (b) The four
channels of the master equation \eqref{eq:master0} for $F_k$. A landing on any of
the $k+1$ sites at $-1,1,\dots,k$ destroys the block. A landing at $0$ with the
sites at distance $1$ empty creates it. A landing at $k+1$ that scares the bird at
$k$ away creates it from a $(k-1)$-void. A hunt empties the wire. (c) The three
landing events that scare no bird, one bird or two birds, with the probabilities
$q_n$ of Eq.~\eqref{eq:q}.}
\end{figure*}

 Figure~\ref{fig:scheme} collects the local
configurations and the elementary events that reappear throughout the paper.

\subsection{Regenerative structure}

The reset target $\varnothing$ is a fixed point of the deterministic part of the
dynamics. After each hunt the system therefore restarts from the same
configuration. The process is therefore a renewal process with the empty wire as the unique renewal state.

The cycle length of the renewal process is distributed as the inter-reset time.
Given that the age of the current cycle is $s$, the whole configuration is
distributed exactly as the no-reset process started from the empty wire at time
zero. In the stationary state the age density is $\bar F(s)/\bar T$. Here $T$ is
the time between two successive hunts, $\psi$ is its distribution, so that
\begin{equation}\bar F(s)=\mathbb P(T>s)=\int_s^\infty\psi(t)dt\end{equation} is the survival function,
and $\bar T=\int_0^\infty t\,\psi(t)dt$ is its mean \cite{Feller,GL01}. Hence for any observable $A$,
\begin{equation}
\avg{A}_\psi
=\frac{1}{\bar T}\int_0^\infty \bar F(s)\avg{A(s)}_0\,ds ,
\label{eq:renewalgen}
\end{equation}
where $\avg{\cdot}_\psi$ is the stationary average under the protocol $\psi$ and
$\avg{\cdot}_0$ denotes the no-reset evolution from the empty configuration. For Poissonian resetting, $\bar F(s)=e^{-rs}$ and $\bar T=1/r$, so we have
\begin{equation}
\avg{A}_r
=\int_0^\infty r e^{-rs}\avg{A(s)}_0\,ds
=r\widetilde A(r),
\label{eq:renewal2}
\end{equation}
with $\widetilde A$ the Laplace transform of the no-reset transient.

Two remarks are in order. First, Eq.~\eqref{eq:renewalgen} holds for any
observable and not only for observables linear in the configuration, because the
complete configuration at age $s$ is a functional of the no-reset trajectory.
This is what allows us to apply it to the void densities, which are
probabilities of multi-site configurations. Second, Eq.~\eqref{eq:renewalgen}
also holds for event densities and hence for their ratios, such as the
probabilities $q_n$ that a landing event scares away $n$ birds, since numerator
and denominator are both of the form~\eqref{eq:renewalgen}.

\section{Global Poissonian resetting}\label{sec:global}
\subsection{Density}
The occupancy density follows from a balance that is exact for every
configuration. Of the $L$ sites, $N$ are occupied and the remaining $L-N$ are
empty, so the fraction of empty sites is $L^{-1}(L-N)=1-\rho$. Each empty site
hosts landings at rate $1$ and each landing creates one bird, so the creation
rate is $L-N=(1-\rho)L$. A bird has $2b$ sites
within its range $b$, and all of them are empty, because any bird there would
have been scared away when the bird landed. Each of these sites hosts landings
at rate $1$ and each such landing scares the bird away, so the scaring rate is
$2b$ per bird. The hunter empties the whole wire at rate $r$, so every bird is
removed by the hunter at rate $r$ and the corresponding loss is $r\rho$ per
site, with all the birds of a given hunt removed at the same instant.
Stationarity of the total bird number requires
\begin{equation}
1-\rho=(2b+r)\rho ,
\label{eq:balance}
\end{equation}
and therefore
\begin{equation}
\rho_r=\frac{1}{2b+1+r}.
\label{eq:density}
\end{equation}
Every term of this balance is exact, which is special to the present model. 

For interacting particles under resetting the corresponding global density equations
require a Dean-Kawasaki or mean-field treatment \cite{Bre24}. The same balance
on a hypercubic lattice of dimension $d$ with range $1$, where a bird has $2d$
sites within range, replaces $2b$ by $2d$ and gives $\rho_r=1/(2d+1+r)$, which
proves the conjecture $\rho=1/(2d+1)$ of Ref.~\cite{KR22} at $r=0$. In the
continuum the same argument gives two units of length per bird and
$\rho_r=1/(2+r)$, in agreement with the result $\rho=1/2$ of Ref.~\cite{KR22}.

Since the creation and scaring rates are exact for every configuration, the
number of birds obeys a closed deterministic equation within a cycle. The empty
sites host landings at the total rate $(1-\rho)L$ and each landing creates one
bird, while each bird is scared away at rate $2b$, because the $2b$ sites within
its range are empty, so that the total loss rate is $2b\rho L$. Between two
hunts the hunter does not act, and therefore
\begin{equation}
\frac{dN}{dt}=(1-\rho)L-2b\rho L .
\label{eq:rhoeqN}
\end{equation}
Dividing by $L$ gives
\begin{equation}
\dot\rho=1-(2b+1)\rho .
\label{eq:rhoeq}
\end{equation}
No mean-field closure is involved, since both rates are fixed by the density
alone for every configuration. The density is therefore a deterministic function
of the age
\begin{equation}
\rho_0(s)=\rho_\infty\bigl(1-e^{-(2b+1)s}\bigr),\qquad
\rho_\infty=\frac{1}{2b+1},
\label{eq:rhot}
\end{equation}
without any configurational noise. 

The reset enters only through the
distribution of the age. Averaging Eq.~\eqref{eq:rhot} over the exponential age
density reproduces Eq.~\eqref{eq:density}, since
$\int_0^\infty re^{-rs}\rho_0(s)ds=1/(2b+1+r)$. Equation~\eqref{eq:rhot}
underlies the autocorrelation computed in later sections, and it is the
reason why the statistics of the occupancy density are simpler than those of the void
densities.

\subsection{Void hierarchy and the exact recursion}\label{sec:voids}

A hunt removes every void at rate $r$ and never creates a new one.  To see how the hunt
enters the equation for $F_k$, consider the block in which site $0$ is occupied
and the next $k$ sites are empty. By
Eq.~\eqref{eq:Fprob} it is present with probability $F_k$. A hunt destroys the
block precisely when the block is present, and the probability of that is the
same $F_k$, so hunts remove the block at rate $rF_k$.
They never create it, because the wire is left empty and no bird sits at site
$0$. The hunt therefore contributes the loss $rF_k$ and no gain, which amounts
to a shift of all the decay rates by $r$. 

Let $E_k=\{n_0=1,n_1=\cdots=n_k=0\}$ denote that block and let $\mathbf{1}_k$ be
its indicator (which equals one when the block is present and zero otherwise, so
that $F_k=\avg{\mathbf{1}_k}$ by Eq.~\eqref{eq:Fprob}). The derivative $\dot F_k$
is then the sum of the rates at which the elementary events turn $\mathbf{1}_k$ from
zero to one, minus the rates at which they turn it from one to zero.

In this subsection we set the range to $b=1$, so that a landing scares the birds within
one site of it, and we return to general $b$ at the end.
The block is destroyed by a landing on any of the $k+1$ sites
$-1,1,\dots,k$ and by a hunt, which gives the loss rate $(k+1+r)F_k$. A landing
at $-1$ scares the bird at $0$, and a landing at any site $1,\dots,k$ puts a bird
inside the interval, so each of these $k+1$ landings destroys $E_k$. A landing at
$k+1$ does not destroy $E_k$, because $E_k$ leaves the occupation of site $k+1$
free. 

The block is created in two ways. First, a landing at site $0$ creates a bird there and clears
the sites at distance $1$, so it produces $E_k$ provided that site $0$ is empty
and that the sites $2,\dots,k$ are also empty, which is an event of probability
\begin{equation}
Q_k=\mathrm{Prob}\bigl(n_0=0,\; n_2=\cdots=n_k=0\bigr).
\label{eq:Qk}
\end{equation}
Second, a landing at site $k+1$ scares the bird at $k$ away and leaves a bird at $k+1$,
which produces $E_k$ from the configuration in which site $0$ is occupied, the
sites $1,\dots,k-1$ are empty and site $k$ is occupied. That configuration is
exactly a $(k-1)$-void, and by \eqref{eq:Fdef} its probability is
\begin{equation}
V_{k-1}=F_{k-1}-F_k .
\label{eq:Vdiff}
\end{equation}
The site
$k+1$ is empty before the landing, because it is adjacent to the bird at $k$, so
the landing occurs at rate $1$ whenever this configuration is present and the
rate of the channel is $V_{k-1}$.  

No other event contributes, because a landing at $j+1$ with
$1\le j\le k-1$ would leave a bird inside the interval. Hence
\begin{equation}
\frac{dF_k}{dt}=-(k+1+r)F_k+Q_k+V_{k-1}.
\label{eq:master0}
\end{equation}

It remains to express $Q_k$ through the $F_k$. Since birds are never adjacent,
$n_0=1$ implies $n_1=0$, and therefore
$\mathrm{Prob}(n_0=1,n_2=\dots=n_k=0)=F_k$. The event
$\{n_2=\cdots=n_k=0\}$ splits into the two cases $n_0=1$ and $n_0=0$, so
subtracting the first case gives
\begin{equation}
Q_k=\mathrm{Prob}\bigl(n_2=\cdots=n_k=0\bigr)-F_k .
\label{eq:Qrel}
\end{equation}
The first term is evaluated by decomposing with respect to the bird closest to
site $2$ on the left. Let that bird occupy site $2-m$, where the integer $m\ge1$
measures how far to the left it sits, so that the $m-1$ sites $3-m,\dots,1$
between it and site $2$ are empty. The cases labelled by $m$ are disjoint, and
they exhaust the event, because the interval $2,\dots,k$ is empty and therefore
has a nearest bird on its left, unless the whole wire is empty, an event of
vanishing probability. In the case $m$, the sites $3-m,\dots,k$ are
empty, so the event requires that bird together with the $k+m-2$ empty sites to
its right, which has probability $F_{k+m-2}$ by Eq.~\eqref{eq:Fprob}. Summing
over $m$, and setting $j=k+m-2$, gives
\begin{equation}
\mathrm{Prob}\bigl(n_2=\cdots=n_k=0\bigr)
=\sum_{m\ge1}F_{k+m-2}=\sum_{j\ge k-1}F_j .
\label{eq:Qsum}
\end{equation}
Inserting Eqs.~\eqref{eq:Qrel} and~\eqref{eq:Qsum} into Eq.~\eqref{eq:master0}
yields the closed master equation
\begin{equation}
\frac{dF_k}{dt}=-(k+2+r)F_k+\sum_{j\ge k-1}F_j+V_{k-1},
\label{eq:Fmaster}
\end{equation}
which is exact for all $k\ge1$ and all $r$.

In the stationary state $dF_k/dt=0$, Eq.~\eqref{eq:Fmaster} becomes a linear
relation among the $F_k$. We write that relation once with index $k$ and once
with index $k+1$ and subtract the second from the first. The two sums differ
only by the single term $F_{k-1}$, so the subtraction eliminates them, and using
$F_{k-1}=F_k+V_{k-1}$  one obtains the local recursion relation
\begin{equation}
(k+4+r)V_k=2F_{k-1},\qquad k\ge1,
\label{eq:recursion}
\end{equation}
with the boundary values $F_0=F_1=\rho_r$. 

For general range $b$ the same
bookkeeping, supplemented by the channels in which one landing scares two birds
inside a void, suggests the recursion below. The factor $2$ on the right-hand side
comes from the two bounding birds of the void, each of which provides a landing
channel from outside, and the shift $k\to k-b$ comes from the range, since a
landing at distance $b$ from one end reaches the void.
\begin{equation}
(k+2b+2+r)V_k=2F_{k-b},\qquad k\ge b,
\label{eq:recursionb}
\end{equation}
with $F_k=\rho_r$ for $k\le b$. Note that Eq.~\eqref{eq:recursionb} has not been proven.

Equation~\eqref{eq:recursion} determines the whole hierarchy from the single
number $\rho_r$. Summing it over $k\ge1$ and using the sum rules
\eqref{eq:sumrules} gives
\begin{align}
\sum_{k\ge1}(k+4+r)V_k
&=\sum_{k\ge1}(k+1)V_k+(3+r)\sum_{k\ge1}V_k\nonumber\\
&=1+(3+r)\rho_r=2 ,
\label{eq:sumcheck}
\end{align}
which is consistent with Eq.~\eqref{eq:density}. The mean gap follows
from the sum rules alone,
\begin{equation}
\avg{k}_r=\frac{1}{\rho_r}-1=2b+r .
\label{eq:meangap}
\end{equation}

For $b=1$ the first void densities obtained from Eq.~\eqref{eq:recursion} are
\begin{align}
V_1&=\frac{2}{(r+3)(r+5)},\qquad
V_2=\frac{2}{(r+3)(r+6)},\notag\\
V_3&=\frac{2}{(r+5)(r+7)},\notag\\
V_4&=\frac{2(r^2+7r+8)}{(r+3)(r+5)(r+6)(r+8)} .
\label{eq:Vk}
\end{align}
At $r=0$ these reduce to $2/15$, $1/9$, $2/35$ and $1/45$, in agreement with
Ref.~\cite{KR22}.

\subsection{Generating function and algebraic tail}\label{sec:gf}

For $b=1$ we define the generating function of the block probabilities
\begin{equation}
F(z)=\sum_{k\ge0}F_k\,z^{k+4}.
\label{eq:Fzdef}
\end{equation}
The shift $z^4$ is chosen so that $F(z)$ is regular at $z=0$ and
$F(z)\sim\rho_r z^4$. Since $F_k=\sum_{j\ge k}V_j$, the same function encodes the
void densities as well, and the summing  turns the factor $k$ of the
recursion into a derivative. Multiplying Eq.~\eqref{eq:recursion} at index $k+1$,
namely $(k+5+r)(F_{k+1}-F_{k+2})=2F_k$, by $z^{k+4}$ and summing over $k\ge0$
converts the recursion into the first-order differential equation
\begin{equation}
(z^2-z)F'(z)+(1-r+rz-2z^2)F(z)=-z^4 .
\label{eq:ode}
\end{equation}
The elementary manipulations that lead from the recursion to
Eq.~\eqref{eq:ode} are collected in Appendix~\ref{app:gf}. The solution regular
at $z=0$ with $F(z)\sim \rho_r z^4$ reads
\begin{equation}
F(z)=(1-z)e^{2z}z^{1-r}\int_0^z dw\,
\frac{e^{-2w}w^{r+2}}{(1-w)^2}.
\label{eq:Fz}
\end{equation}
The integrating factor is $e^{-2z}z^{r-1}/(1-z)$. It is chosen so that
multiplication by it turns the left-hand side of Eq.~\eqref{eq:ode} into a total
derivative, which reduces the equation to a quadrature. At $r=0$ the integral can be
performed and Eq.~\eqref{eq:Fz} reduces to
\begin{equation}
F(z)=\tfrac12\bigl[z+z^2-z(1-z)e^{2z}\bigr],
\label{eq:Fz0}
\end{equation}
in agreement with Ref.~\cite{KR22}.

The large-$k$ behaviour of $V_k$ is controlled by the singularity of $F(z)$ at
$z=1$, which originates from the pole of the integrand in Eq.~\eqref{eq:Fz} at
$w=1$. Let
\begin{equation}
g(w)=e^{-2w}w^{r+2},
\label{eq:g}
\end{equation}
so that $g(1)=e^{-2}$ and $g'(1)=re^{-2}$. Expanding $g$ about $w=1$ and
integrating term by term,
\begin{equation}
\begin{split}
(1-z)\int_0^z\frac{g(w)}{(1-w)^2}dw
&=g(1)+g'(1)(1-z)\ln(1-z)\\
&\quad+O\bigl((1-z)^2\bigr),
\end{split}
\label{eq:sintegral}
\end{equation}
where the logarithm is generated by the simple pole of the integrand. Combining
Eqs.~\eqref{eq:Fz} and~\eqref{eq:sintegral} gives
\begin{equation}
\begin{split}
F(z)&=z^{1-r}e^{2(z-1)}\bigl[1+r(1-z)\ln(1-z)\\
&\qquad+O\bigl((1-z)^2\bigr)\bigr],\qquad z\to1 .
\end{split}
\label{eq:Fsing}
\end{equation}
Since the prefactor $z^{1-r}e^{2(z-1)}$ equals unity at $z=1$, it has no
nonanalytic part and contributes to the coefficients only through its Taylor
series. The algebraic part of the coefficients comes from the logarithm alone,
and
\begin{equation}
[z^n](1-z)\ln(1-z)=\frac{1}{n(n-1)},\qquad n\ge2,
\label{eq:coeflog}
\end{equation}
so the coefficients of Eq.~\eqref{eq:Fsing} give
\begin{align}
F_k&=\frac{r}{k^2}\Bigl[1-\frac{1+2r}{k}+O\bigl(k^{-2}\bigr)\Bigr],\nonumber\\
V_k&=\frac{2r}{k^3}\Bigl[1-\frac{3(1+r)}{k}+O\bigl(k^{-2}\bigr)\Bigr]
\label{eq:tail}
\end{align}
for $b=1$ and any $r>0$. The correction terms follow from the asymptotic
solution of the recursion and are derived in Appendix~\ref{app:tail}.

\begin{figure*}[t]
\includegraphics[width=\textwidth]{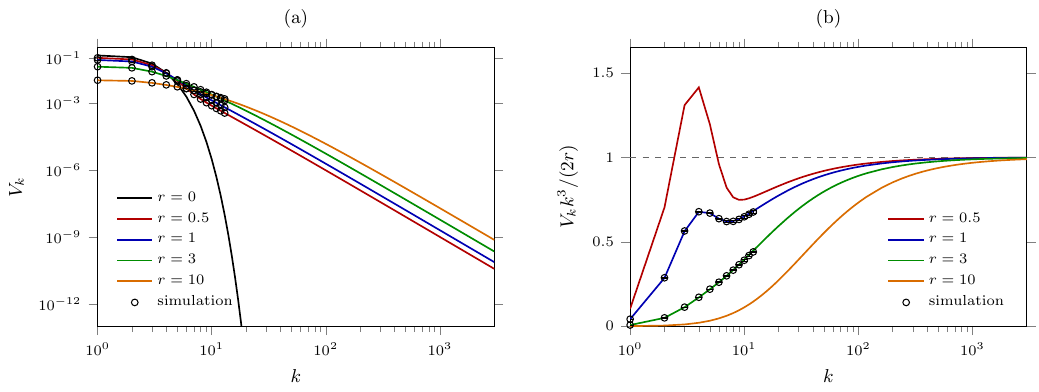}
\caption{\label{fig:tail}Void densities for Poissonian resetting.
(a) The void density $V_k$ for $r=0$, $0.5$, $1$, $3$ and $10$. Full lines are
the exact recursion \eqref{eq:recursion} and the symbols are the kinetic Monte
Carlo data. At $r=0$ the distribution is factorial and is shown for comparison
with the algebraic law \eqref{eq:tail} that holds for any $r>0$.
(b) The same data scaled by $k^3/(2r)$, which tends to unity for every $r>0$
according to Eq.~\eqref{eq:tail}. The peak at small $k$ is the crossover from
the factorial pushy-bird distribution.}
\end{figure*}

From Eq.~\eqref{eq:tail} we see that, at $r=0$, the
coefficient of the logarithm vanishes, the branch point disappears, $F(z)$
reduces to the entire function \eqref{eq:Fz0}, and the PB tail is factorial. For
any $r>0$ the logarithm reappears with coefficient $r$ and the tail becomes
algebraic. The transition is a singular perturbation, since an arbitrarily small
reset rate changes the functional class of the gap distribution. 
Eq.~\eqref{eq:tail} also shows
$V_k=A(r)\,k^{-3}[1+O(1/k)]$ with $A(r)=2r$, so the exponent is the same for
every $r$ while the coefficient is proportional to $r$. Every $r>0$ therefore gives an
algebraic distribution with the same exponent and a different amplitude, so the
critical states form a one-parameter family, a critical line, rather than a
single critical point. In other words, the hunter tunes the distance to
criticality to zero for any nonzero rate and uses $r$ only to set the
amplitude.
Figure~\ref{fig:tail} compares the recursion \eqref{eq:recursion} and the tail
\eqref{eq:tail} with the simulation for five reset rates. The scaled density
$V_kk^3/(2r)$ approaches unity in every case, and the deviations at small $k$ are
the crossover from the factorial distribution.

The exponent can be understood by power matching. Inserting the ansatz
$V_k\sim Ck^{-\alpha}$ into Eq.~\eqref{eq:recursion} gives, at leading order,
$Ck^{1-\alpha}=2Ck^{1-\alpha}/(\alpha-1)$ and hence $\alpha=3$. The reset term
$rV_k=C r k^{-\alpha}$ is one power lower and does not affect the exponent.
The amplitude requires the full generating function.

\subsection{Event statistics}\label{sec:events}

Landings occur on the empty sites, each at rate $1$, and the density of empty
sites is $1-\rho_r$, because a fraction $\rho_r$ of the sites carries a bird. The
total landing rate is therefore $1-\rho_r$ per site. We write $q_n$ for the
probability that a randomly chosen landing scares away exactly $n$ birds and
$\ell_n$ for the density of the landings that do so. In the stationary state the
probability is the rate divided by the total rate, that is
\begin{equation}q_n=\frac{\ell_n}{1-\rho_r}.\end{equation} The rest of this subsection evaluates the three
densities $\ell_n$ for $b=1$.

The value $n=2$ requires a landing inside a $1$-void, and each $1$-void contains
exactly one site, so $\ell_2=V_1$. The value $n=1$ requires a landing on a site
adjacent to exactly one bird. There are $2\rho_r$ neighbours of all the birds and
$2V_1$ of them belong to a $1$-void, so $2(\rho_r-V_1)$ sites are neighbours of
exactly one bird and $\ell_1=2(\rho_r-V_1)$. The remaining landings scare nobody.
They occur on the sites that are at distance at least two from every bird, and a
$k$-void with $k\ge3$ contains exactly $k-2$ such interior sites, so
$\ell_0=\sum_{k\ge3}(k-2)V_k=1-3\rho_r+V_1$, where the identity follows from
$\sum_k(k+1)V_k=1$. Hence
\begin{align}
q_2&=\frac{V_1}{1-\rho_r},\qquad
q_1=\frac{2(\rho_r-V_1)}{1-\rho_r},\notag\\
q_0&=\frac{1-3\rho_r+V_1}{1-\rho_r}.
\label{eq:q}
\end{align}
With Eq.~\eqref{eq:Vk} this gives
\begin{align}
q_2&=\frac{2}{(r+2)(r+5)},\qquad
q_1=\frac{2(r+3)}{(r+2)(r+5)},\notag\\
q_0&=\frac{r^2+5r+2}{(r+2)(r+5)} .
\label{eq:qclosed}
\end{align}
Three combinations have a direct physical meaning. The normalisation is
$q_0+q_1+q_2=1$. The mean number of birds scared per landing is the ratio of the
total scaring rate $2b\rho_r$ to the total landing rate $1-\rho_r$, hence
\begin{equation}
q_1+2q_2=\frac{2b\rho_r}{1-\rho_r}=\frac{2b}{2b+r},
\label{eq:qmean}
\end{equation}
and
\begin{equation}
q_0-q_2=\frac{r}{2b+r}
\label{eq:qdiff}
\end{equation}
is the fraction of all bird deaths caused by the hunter, since each bird is
scared at rate $2b$ and killed at rate $r$. At $r=0$ Eq.~\eqref{eq:qclosed}
reduces to $q_0=q_2=1/5$ and $q_1=3/5$, in agreement with Ref.~\cite{KR22}.

\subsection{Pair correlations and long-range order}\label{sec:corr}
For $b=1$ the pair correlation function  $C_j=\avg{n_0n_j}$ is the probability
that two sites separated by $j$ lattice spacings are both occupied by birds, and
its connected part $C_j-\rho_r^2$ measures the correlation in excess of the
uncorrelated value $\rho_r^2$.

Since birds are never adjacent, we have $C_1=0$. For $j=2$ the two occupied
sites are separated by one empty site and for $j=3$ by two empty sites, so
$C_2=V_1$ and $C_3=V_2$ receive a single contribution, as in
Eq.~\eqref{eq:Vk}.

The pair correlation closes on itself. Consider the event that sites $0$ and $j$
are both occupied, which holds with probability $C_j$. For $j\ge3$ it is
destroyed by a landing on any of the four sites $-1,1,j-1,j+1$. Those sites are
empty by the exclusion and each of them hosts landings at rate $1$, so the loss
rate is $4C_j$. The event is created only by a landing on site $0$ or on site
$j$, because a bird can appear only where a landing occurs. A landing on site $0$
requires that site to be empty and leaves a bird there, so it produces the pair
whenever site $j$ is occupied. That event has probability
\begin{equation}
\begin{split}
\mathrm{Prob}\bigl(n_0=0,\;n_j=1\bigr)
&=\mathrm{Prob}(n_j=1)\\
&\quad-\mathrm{Prob}\bigl(n_0=1,\;n_j=1\bigr)\\
&=\rho_r-C_j ,
\end{split}
\label{eq:prob0j}
\end{equation}
and the same holds at site $j$. The hunt contributes the loss $-rC_j$. Neither
creation channel reaches the other bird, and the interior of the interval enters
nowhere. Stationarity therefore requires
\begin{equation}
0=-(4+r)C_j+2(\rho_r-C_j),
\label{eq:Cjbal}
\end{equation}
which gives
\begin{equation}
C_j=\frac{2\rho_r}{6+r}=\frac{2}{(r+3)(r+6)},\qquad j\ge3,
\label{eq:Cjall}
\end{equation}
where Eq.~\eqref{eq:density} has been used with $b=1$. For $j=2$ the birds at
$0$ and at $2$ share site $1$ as a destruction channel, so three sites remain and
$C_2=2\rho_r/(5+r)=2/[(r+3)(r+5)]=V_1$. For general $b$ the same counting gives
\begin{equation}
C_j=
\begin{cases}
0, & j\le b,\\[1mm]
\dfrac{2\rho_r}{2b+j+1+r}, & b<j\le 2b,\\[2mm]
\dfrac{2\rho_r}{4b+2+r}, & j\ge 2b+1,
\end{cases}
\label{eq:Cjgen}
\end{equation}
because the two neighbourhoods share $2b-j+1$ sites in the intermediate range.

 Subtracting $\rho_r^2$ we obtain the
connected correlation
\begin{equation}
C_j-\rho_r^2=\frac{r}{(r+3)^2(r+6)}=\mathrm{Var}(\rho)
\qquad (j\ge3),
\label{eq:corr}
\end{equation}
where $\mathrm{Var}(\rho)$ is the variance of the stationary density. The connected correlation therefore does not decay with
distance. It jumps from
\begin{equation}
C_2-\rho_r^2=\frac{r+1}{(r+3)^2(r+5)}
\label{eq:C2conn}
\end{equation}
at distance $2$ to the constant \eqref{eq:corr} for all $j\ge3$.

The physical origin of this behaviour is the global character of the reset. The density is a deterministic function of the age. Let
$\avg{\cdot|A}$ denote the average at fixed age $A$, that is the average over the
configurations of the no-reset transient at that age. It is then useful to write
$n_i=\rho(A)+\xi_i$, so that $\avg{\xi_i|A}=0$ by the definition of $\rho(A)$. Then
\begin{equation}
C_j=\avg{\rho^2}+\avg{\xi_0\xi_j}
=\rho_r^2+\mathrm{Var}(\rho)+\avg{\xi_0\xi_j} .
\label{eq:decomp}
\end{equation}
The first two terms are common to all pairs, and the last one describes the
short-range correlations of the local environment. Equation~\eqref{eq:corr}
states that $\avg{\xi_0\xi_j}=0$ for $j\ge3$, so the only local correlation is
the one at distance $2$. The algebraic tail \eqref{eq:tail} of the void
distribution does not appear in $C_j$, because the interior of the interval enters
nowhere in the balance \eqref{eq:Cjbal}, which leaves only the $j$-independent
variance. Global resetting thus produces correlations of
mean-field type, with an amplitude that vanishes at $r=0$ as
$\mathrm{Var}(\rho)\simeq r/54$ (the small-$r$ limit of Eq.~\eqref{eq:var}). Correlations of this kind, created by the
common resetting and absent between particles that would otherwise move
independently, have also been obtained for a diffusive gas under simultaneous
non-Poissonian resetting \cite{dBMS26}.

\subsection{Density autocorrelation}\label{sec:autocorr}

Because the $\rho_0(s)$ is deterministic in the cycle, as expressed by
Eq.~\eqref{eq:rhot}, the two-time correlation can be decomposed according to
whether a hunt occurs in the interval $(0,t)$. If no hunt occurs, the age at
time $t$ is $A+t$. If the last hunt before $t$ occurred a time $t-s$ ago, the
density at time $t$ is $\rho_0(t-s)$. In the integral below the factor
$re^{-rA}$ is the stationary age density of the initial state, the factor
$e^{-rt}$ is the probability that no hunt occurs in the interval, and
$re^{-r(t-s)}ds$ is the probability that the last hunt before $t$ occurred
between $s$ and $s+ds$ ago. Hence, the density autocorrelation is
\begin{align}
\avg{\rho(t)\rho(0)}_r
=\int_0^\infty &r e^{-rA}\rho_0(A)\Bigl[e^{-rt}\rho_0(A+t)\nonumber\\
&+\int_0^t r e^{-r(t-s)}\rho_0(t-s)ds\Bigr]dA .
\label{eq:acint}
\end{align}
The integrals are elementary and are performed in Appendix~\ref{app:ac}. The
result is
\begin{equation}
\avg{\rho(t)\rho(0)}_r-\rho_r^2
=\frac{r}{(r+3)^2(r+6)}\,e^{-(r+3)t}.
\label{eq:autocorr}
\end{equation}
The factor $e^{-rt}$ of the branch without a hunt is cancelled by an equal term
of the branch with a hunt, so the only surviving time dependence is the product of the
reset survival and the internal decay, and the relaxation rate is the full
internal-plus-reset rate $3+r$ and not the reset rate $r$ alone. 

\begin{figure*}[t]
\includegraphics[width=\textwidth]{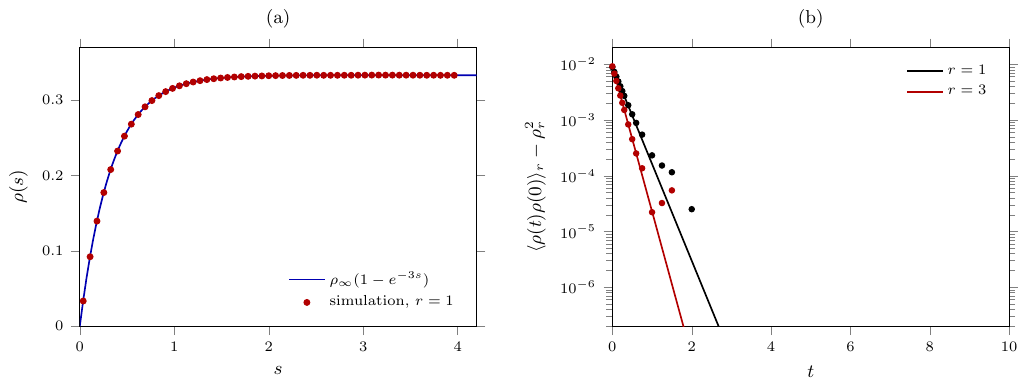}
\caption{\label{fig:density}Density relaxation and autocorrelation.
(a) The density in the cycle that follows a hunt, as a function of the age.
The full line is Eq.~\eqref{eq:rhot} with $b=1$ and the symbols are the Monte
Carlo data for $r=1$. The relaxation rate $2b+1$ does not contain the reset
rate.
(b) The stationary autocorrelation of the density for $r=1$ and $r=3$. Symbols
are the simulation and full lines are Eq.~\eqref{eq:autocorr}. The decay rate is
the shifted rate $r+3$ and the amplitude is the variance \eqref{eq:var}.}
\end{figure*}

At $t=0$,
Eq.~\eqref{eq:autocorr} reproduces the variance of $\rho$ under the age mixture,
\begin{equation}
\mathrm{Var}(\rho)=\frac{2}{(r+3)(r+6)}-\frac{1}{(r+3)^2}
=\frac{r}{(r+3)^2(r+6)},
\label{eq:var}
\end{equation}
which is the quantity that enters the long-range correlation \eqref{eq:corr}.
For general range $b$ the same calculation with the internal rate
$\lambda=2b+1$ gives the rate $\lambda+r$ and the amplitude
$r/[(r+\lambda)^2(r+2\lambda)]$. Figure~\ref{fig:density} compares the cycle
density \eqref{eq:rhot} and the autocorrelation \eqref{eq:autocorr} with the
simulation.

More generally, for an observable that is a finite sum of exponentials in the
age, $f(A)=\sum_i a_i e^{-p_iA}$, the same decomposition gives
\begin{equation}
\begin{split}
\avg{f(t)f(0)}_r-\bar f^{\,2}
&=\sum_{i,j}a_ia_j\frac{r}{r+p_i+p_j}e^{-(r+p_j)t}\\
&\quad-\bar f\sum_j a_j\frac{r}{r+p_j}e^{-(r+p_j)t},
\end{split}
\label{eq:spectral}
\end{equation}
with $\bar f=\sum_j a_j r/(r+p_j)$. The terms with the unshifted rate $r$ cancel
between the two sums, and the surviving relaxation rates are shifted by $r$. For
the density, $f(A)=\tfrac13(1-e^{-3A})$ and Eq.~\eqref{eq:spectral} reduces to
Eq.~\eqref{eq:autocorr}.

\section{General reset-time distribution}\label{sec:general}
In the last section, we have focused on the Poissonian resetting. Here, we study the model with general global resettings, and also some other variants. In Sec. \ref{sec:memory}, we also discuss the resetting with memory.
\subsection{Universal algebraic tail}

For an arbitrary inter-reset distribution the renewal formula
\eqref{eq:renewalgen} gives
\begin{equation}
V_k^{(\psi)}=\frac{1}{\bar T}\int_0^\infty\bar F(s)V_k^{(0)}(s)\,ds ,
\label{eq:master}
\end{equation}
where $V_k^{(0)}(s)$ is the void density of the no-reset transient at age $s$
and $V_k^{(\psi)}$ is its stationary value under the protocol $\psi$. 

The large-$k$ tail of the void density is therefore controlled by the
small-age behaviour of the no-reset void density. A void of length $k$ survives
at age $s$ only when its $k$ interior sites have remained empty, which is an event of
probability $e^{-ks}$. So for $k\gg1$ the integral is confined to
$s\lesssim1/k$. At age $s\ll1$ the landing attempts on different sites are independent
to leading order: each site is occupied with probability
$1-e^{-s}\simeq s$, and $k$ specified sites are empty with probability
$e^{-ks}$. A $k$-void requires its two end sites to be occupied and its $k$
interior sites to be empty, hence
\begin{equation}
V_k^{(0)}(s)\simeq s^2e^{-ks},\qquad s\ll1,\ ks\lesssim1 .
\label{eq:smallt}
\end{equation}
The probability that the two end sites are occupied is $s^2$ up to corrections of
order $s^3$, which come from the scaring events that can empty a site again, and
the relative error of the leading term is of order $1/k$, because the integral is
cut off at $s\sim1/k$. Inserting Eq.~\eqref{eq:smallt} into
Eq.~\eqref{eq:master} gives, for $k\gg1$,
\begin{equation}
V_k^{(\psi)}\simeq\frac{1}{\bar T}\int_0^\infty
\bar F(s)\,s^2e^{-ks}\,ds .
\label{eq:master2}
\end{equation}
The factor $e^{-ks}$ confines the integral to $s\sim1/k$, so only the behaviour
of the age density $P=\bar F/\bar T$ near zero age matters. Suppose that
\begin{equation}
P(s)\simeq c\,s^q,\qquad s\to0,
\label{eq:agepow}
\end{equation}
with $q>-3$. Within the range that contributes, the power law replaces the exact
age density, and
\begin{align}
V_k^{(\psi)}&\simeq\int_0^\infty P(s)\,s^2e^{-ks}ds\nonumber\\
&\simeq c\int_0^\infty s^{q+2}e^{-ks}ds
=c\,\Gamma(3+q)\,k^{-(3+q)},
\label{eq:agerule}
\end{align}
where the integral converges for $q>-3$ and $\Gamma$ is the gamma function. A
proper distribution without an atom at zero has $\bar F(0)=1$, hence $c=1/\bar T$
and $q=0$, and Eq.~\eqref{eq:agerule} becomes
\begin{equation}
V_k^{(\psi)}\simeq\frac{2}{\bar T}\,k^{-3}
\Bigl[1+O\bigl(k^{-1}\bigr)\Bigr],
\qquad k\to\infty ,
\label{eq:universal}
\end{equation}
because $\int_0^\infty s^2e^{-ks}ds=2/k^3$ and the relative corrections are of order
$1/k$. 

From Eq.~\eqref{eq:universal} we can see that  the exponent $3$ is universal for any resetting with a finite
mean, and the amplitude depends on the distribution only through its mean.
Poissonian hunting has $\bar T=1/r$, and Eq.~\eqref{eq:universal} then reproduces
the leading term $2r/k^3$ of Eq.~\eqref{eq:tail}. The exponent is selected by the
way in which the age density behaves at zero age, so it is a property of the
hunting protocol and not of the geometry of the carriers. Only the neighbourhood
of $s=0$ matters, which is why the exponent is insensitive to the rest of the
protocol.

The same argument gives the cumulative distribution. Since
$\sum_{j\ge k}j^{-3}\simeq1/(2k^2)$,
\begin{equation}
F_k^{(\psi)}\simeq\frac{1}{\bar T}\,k^{-2},
\label{eq:universalF}
\end{equation}
in agreement with Eq.~\eqref{eq:tail} for Poissonian resetting.

\subsection{Density and density variance}

For an arbitrary protocol $\psi$ the stationary density follows from
Eq.~\eqref{eq:renewalgen} applied to $n_0$. Let
\begin{equation}
\hat\psi(s)=\int_0^\infty e^{-st}\psi(t)dt
\label{eq:laplacepsi}
\end{equation}
be the Laplace transform of $\psi$. Since $\bar F(s)=\int_s^\infty\psi(t)dt$ and
$\bar F(0)=1$, an integration by parts gives
$\int_0^\infty\bar F(s)e^{-\lambda s}ds=[1-\hat\psi(\lambda)]/\lambda$. With
$\rho_0(s)=\rho_\infty(1-e^{-\lambda s})$, $\lambda=2b+1$ and
$\rho_\infty=1/\lambda$, Eq.~\eqref{eq:renewalgen} then gives
\begin{equation}
\rho_\psi=\rho_\infty\Bigl[1-\frac{1-\hat\psi(\lambda)}{\lambda\bar T}\Bigr].
\label{eq:rhopsi}
\end{equation}

The variance of the density is also a pure age average, since $\rho(s)$ is
deterministic. Averaging
$\rho_0(s)^2=\rho_\infty^2(1-2e^{-\lambda s}+e^{-2\lambda s})$ over the age
density gives
$\avg{\rho_\psi^2}=\rho_\infty^2[1-2a_\lambda/\lambda+a_{2\lambda}/(2\lambda)]$,
and subtracting $\rho_\psi^2$ from it, with
$a_s\equiv[1-\hat\psi(s)]/\bar T$, one finds
\begin{equation}
\mathrm{Var}(\rho_\psi)
=\rho_\infty^2\Bigl[\frac{a_{2\lambda}}{2\lambda}
-\frac{a_\lambda^2}{\lambda^2}\Bigr].
\label{eq:varpsi}
\end{equation}
For $b=1$, $\lambda=3$ and $\rho_\infty=1/3$, so
$\mathrm{Var}(\rho_\psi)=\frac19[a_6/6-a_3^2/9]$, and for the exponential
distribution $a_s=rs/(r+s)$, which reduces Eqs.~\eqref{eq:rhopsi}
and~\eqref{eq:varpsi} to $1/(r+3)$ and $r/[(r+3)^2(r+6)]$ respectively.

\subsection{Periodic hunter}\label{sec:periodic}

For a deterministic period $T$ the inter-reset time is fixed, so
$\bar F(s)=1$ for $s<T$ and $\bar F(s)=0$ for $s\ge T$, and $\bar T=T$. The age
is therefore uniformly distributed on $[0,T]$, and Eq.~\eqref{eq:renewalgen}
reduces to the uniform time average
\begin{equation}
V_k^{(T)}=\frac1T\int_0^T V_k^{(0)}(s)\,ds .
\label{eq:periodicavg}
\end{equation}
The PB transient reaches its stationary value on the $O(1)$ time scale set by the
local dynamics and stays there until the next hunt. Splitting the integral at
$s\simeq1$ therefore separates the young ages from the  stationary plateau,
\begin{equation}
\frac1T\int_0^T V_k^{(0)}(s)\,ds\simeq
\frac1T\int_0^1 s^2e^{-ks}ds+V_k^{\rm PB}\frac{T-1}{T} .
\label{eq:periodicsplit}
\end{equation}

For $k\gg1$ the first integral of Eq. \eqref{eq:periodicsplit} differs from $\int_0^\infty s^2e^{-ks}ds=2/k^3$ by
a term that is exponentially small in $k$, because the lower cutoff $s\simeq1$
lies far beyond the range $s\lesssim1/k$ that contributes, so
\begin{equation}
V_k^{(T)}\simeq V_k^{\rm PB}+\frac{2}{Tk^3},\qquad
V_k^{\rm PB}=\frac{2^{k+1}k(k+3)}{(k+4)!}
\label{eq:periodic}
\end{equation}
for $b=1$. The two terms have opposite trends. The factorial term decreases
faster than any power of $k$, while the algebraic term decreases as $k^{-3}$,
so their ratio $TV_k^{\rm PB}k^3/2$ falls monotonically once $k\gtrsim2e$ and the
two terms cross exactly once. We call that value $k_*$, so that
\begin{equation}
V_{k_*}^{\rm PB}=\frac{2}{Tk_*^3}.
\label{eq:kstardef}
\end{equation}
Stirling's formula turns the factorial factor into
$V_k^{\rm PB}\simeq(2e/k)^k2k^{3/2}/\sqrt{2\pi k}$, so taking logarithms of
Eq.~\eqref{eq:kstardef} gives
\begin{equation}
k_*\ln\frac{2e}{k_*}+\frac32\ln k_*-\frac12\ln(2\pi k_*)
=-\ln T-3\ln k_*+\ln2 .
\label{eq:kstarlog}
\end{equation}
The left side is dominated by $k_*\ln k_*$ and the right side by $\ln T$, since
the remaining terms grow only logarithmically, so
Eq.~\eqref{eq:kstarlog} reduces to
\begin{equation}
k_*\ln\bigl[k_*/(2e)\bigr]\simeq\ln T .
\label{eq:kstareq}
\end{equation}
Setting $k_*=2eu$ turns Eq.~\eqref{eq:kstareq} into $2eu\ln u=\ln T$, whose
solution is $u=\exp W(\ln T/(2e))$ with $W$ the Lambert function, and since
$We^W=\ln T/(2e)$ this is
\begin{equation}
k_*\simeq\frac{\ln T}{W\bigl(\ln T/(2e)\bigr)}
\sim\frac{\ln T}{\ln\ln T},
\label{eq:kstar}
\end{equation}
where the last form uses $W(x)\simeq\ln x$ for large $x$. For $T=10$, $100$,
$1000$ and $10^4$ one finds $k_*=7$, $9$, $11$ and $12$. For $k\ll k_*$ the factorial PB behaviour
dominates, while for $k\gg k_*$ the universal $k^{-3}$ tail emerges. Since the
crossover is only logarithmic in the period, a periodic hunter with a long
period still produces the algebraic tail over a wide range of $k$. This
corrects the naive expectation that a periodic hunter would preserve the
factorial tail indefinitely. Our simulations confirm Eq.~\eqref{eq:periodic} for
$T=10$, $100$ and $1000$ (Fig.~\ref{fig:general}), where the symbols leave the
pushy-bird curve at the predicted $k_*$ and flatten onto the plateau $2/T$.

\subsection{Heavy-tailed resetting and the aging phase}

Consider a heavy-tailed distribution, that is a survival function with a
power-law tail,
\begin{equation}
\bar F(s)\sim(s/t_0)^{-a},\qquad s\gg t_0 ,
\label{eq:powertail}
\end{equation}
with $0<a<2$. The tail is called heavy because it decays as a power of $s$ rather
than exponentially, so it controls the moments of the inter-reset time. 

For $1<a<2$ the mean $\bar T$ is finite while the variance diverges, so the
stationary analysis applies and the exponent stays at $3$. The heavy tail then
enters only through the corrections, because the integral \eqref{eq:master2} is
dominated by $s\sim1/k$ while the power law holds only for $s\gg t_0$. The two
ranges of $k$ behave differently. When $kt_0\ll1$ the region that dominates lies
inside the tail, where $\bar F(s)=(s/t_0)^{-a}$, and the integral gives
$\Gamma(3-a)t_0^ak^{a-3}$ instead of $2/k^3$, a relative correction of order
$(kt_0)^a$. When $kt_0\gg1$ the region that dominates is $s\sim1/k\ll t_0$,
where $\bar F\simeq1$, and the tail contributes only through $s\gtrsim t_0$,
where the factor $e^{-ks}$ is exponentially small, so the correction is of order
$(kt_0)^2e^{-kt_0}$. Hence
\begin{equation}
V_k=\frac{2}{\bar T k^3}
\begin{cases}
\bigl[1+O\bigl((kt_0)^a\bigr)\bigr], & kt_0\ll1,\\[2pt]
\bigl[1+O\bigl((kt_0)^2e^{-kt_0}\bigr)\bigr], & kt_0\gg1 .
\end{cases}
\label{eq:finitea}
\end{equation}
In neither range does an intermediate power law $k^{-(3-a)}$ appear. That
exponent requires a divergent mean, because the normalisation $1/\bar T$ must
then be replaced by the explicit time-dependent factor of the aging regime.

\begin{figure*}[t]
\includegraphics[width=\textwidth]{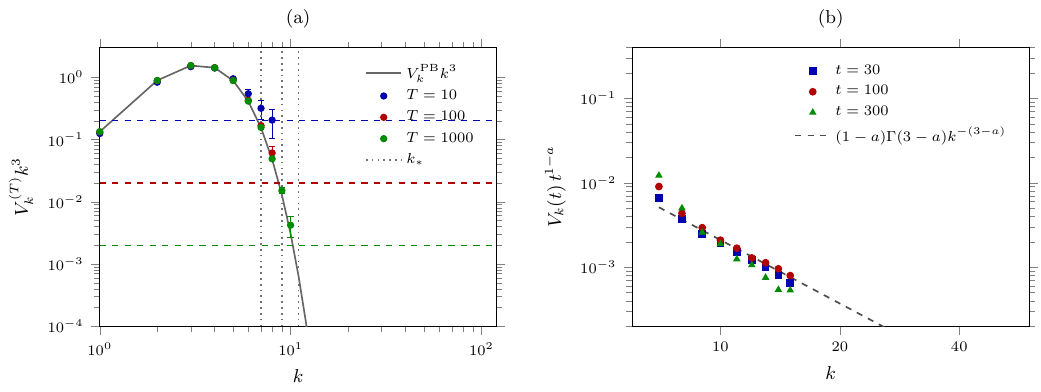}
\caption{\label{fig:general}General reset-time distributions.
(a) The scaled void density $V_k^{(T)}k^3$ for a periodic hunter with $T=10$,
$100$ and $1000$. The grey line is the pushy-bird result
$V_k^{\rm PB}k^3$ and the horizontal dashed lines are the predicted plateaus
$2/T$ of Eq.~\eqref{eq:periodic}. The dotted vertical lines mark the crossovers
$k_*$ of Eq.~\eqref{eq:kstar}. The crossover from the factorial to the algebraic
regime moves to larger $k$ as $T$ grows, in agreement with
Eq.~\eqref{eq:kstar}.
(b) The aging collapse for a power-law reset-time distribution with $a=0.5$. The
quantity $V_k(t)t^{1-a}$ is plotted against $k$ for three observation times and
the dashed line is the parameter-free prediction of
Eq.~\eqref{eq:aging}.}
\end{figure*}

For $a\le1$ the mean diverges and the process ages. The loss of stationarity
for a divergent mean is the resetting analogue of the ergodicity transitions
discussed in Ref.~\cite{BFM23}. At time $t$ after the hunter
is switched on, the age density of the renewal process is
$P(S\in ds)\propto t^{a-1}s^{-a}ds$ for $0<s<t$ \cite{GL01}, so that
\begin{align}
V_k(t)&=\int_0^t P(S\in ds)V_k^{(0)}(s)\nonumber\\
&\simeq(1-a)t^{a-1}\int_0^t s^{2-a}e^{-ks}ds .
\label{eq:ageint}
\end{align}
For $kt\gg1$ the upper limit may be replaced by infinity, which gives
\begin{equation}
V_k(t)\simeq
\begin{cases}
(1-a)\Gamma(3-a)\,t^{-(1-a)}k^{-(3-a)}, & 0<a<1,\\[2pt]
k^{-2}/\ln t, & a=1,
\end{cases}
\label{eq:aging}
\end{equation}
where the case $a=1$ follows from $P(S\in ds)=s^{-1}ds/\ln t$ and
$\int_0^\infty se^{-ks}ds=k^{-2}$. Heavy-tailed resetting therefore provides a
continuous tuning of the gap exponent between $2$ and $3$
(Fig.~\ref{fig:general}). This is the age rule \eqref{eq:agerule} with
$P(s)\simeq(1-a)t^{a-1}s^{-a}$, that is $q=-a$ and
$c=(1-a)t^{a-1}$.
The scaling form \eqref{eq:aging} applies to the window $t_0\ll1/k\ll1$, in which
the young age that dominates the integral still lies in the power-law part of
$\bar F$. For $a=1$ the amplitude is fixed only up to a constant inside the
logarithm, since a short-age cutoff $s_0$ replaces $\ln t$ by $\ln(t/s_0)$.
Our simulations reproduce Eq.~\eqref{eq:aging} with the amplitude fixed by the
power law and no adjustable parameter (Fig.~\ref{fig:general}).

The density itself equilibrates even in the aging phase. Since it only requires
ages $s\gtrsim1$, the same integral with $\rho_0$ in place of $V_k^{(0)}$ gives
\begin{equation}
\rho(t)=\frac{1}{2b+1}
-\frac{\Gamma(2-a)}{(2b+1)^{2-a}}\,t^{-(1-a)}+\cdots,
\label{eq:rhoaging}
\end{equation}
while the large-$k$ tail is controlled by the young ages $s\sim1/k$. The mean gap
also equilibrates, $\avg{k}\to2b$. 

The second moment of the gap distribution behaves differently in the two phases.
For $a<1$ the tail \eqref{eq:aging} gives
$\sum_kk^2V_k\propto\sum_{k\lesssim L}k^{-(1-a)}\propto L^{a}$, so the second
moment diverges as a power of the system size. For $a>1$ the stationary tail
gives
\begin{equation}
\sum_{k\lesssim L}k^2V_k\simeq\frac{2}{\bar T}\ln L
\ \Longrightarrow\
\avg{k^2}\simeq\frac{2}{\rho_\psi\bar T}\ln L ,
\label{eq:k2}
\end{equation}
which for Poissonian resetting with $b=1$ reads
$\avg{k^2}\simeq2r(3+r)\ln L$. The logarithmic divergence of the second moment is
the most convenient numerical signature of the critical gap distribution.

\subsection{Resetting with memory}\label{sec:memory}

\begin{figure}[t]
\includegraphics[width=0.72\columnwidth]{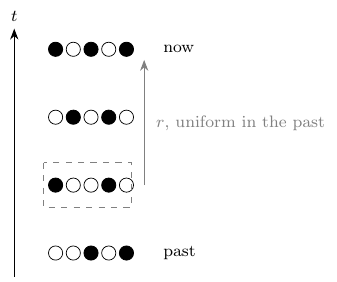}
\caption{\label{fig:memscheme}Memory of the flock. At rate $r$ the configuration
is replaced by the configuration at a time chosen uniformly from the interval
between the initial time and the present one, Eq.~\eqref{eq:memmaster}. Filled
circles are birds and open circles are empty sites.}
\end{figure}

Every protocol considered so far returns the wire to a configuration that is
atypical of the stationary dynamics, i.e. the empty wire in the Poissonian case and a
rare young configuration in the aging phase. A different class of protocols
returns the system to a state that it visited in its own past. At rate $r$ the
configuration is replaced by the configuration at a time chosen uniformly from
$[0,t]$ (Fig.~\ref{fig:memscheme}). This is the preferential relocation protocol of Ref.~\cite{Boyer14},
which models the return of foragers to previously visited sites. Related memory
protocols are discussed in Refs.~\cite{BEM17,BM24}.

The natural reading is that the memory belongs to the flock and not to the
hunter, since the birds return to an arrangement that they used before and the
hunter only sets the rate.

The mean block probability obeys
\begin{equation}
\frac{dF_k}{dt}=-(k+2)F_k+\sum_{j\ge k-1}F_j+V_{k-1}+r(\bar F_k-F_k),
\label{eq:memmaster}
\end{equation}
together with
\begin{equation}
\frac{d\bar F_k}{dt}=\frac{F_k-\bar F_k}{t},\qquad
\bar F_k(t)=\frac1t\int_0^tF_k(s)\,ds .
\label{eq:memaverage}
\end{equation}
The two equations follow from the decomposition of Sec.~\ref{sec:voids}.
Without the reset, $F_k$ obeys Eq.~\eqref{eq:Fmaster} with $r=0$, so the first
three terms of Eq.~\eqref{eq:memmaster} are the landing channels. At rate $r$ the configuration is replaced by
the one at a past time chosen uniformly from $[0,t]$. The block is then present
with the probability that it was present at that past time, averaged over the
choice of time, which is exactly $\bar F_k$. The replacement therefore removes
the block at rate $rF_k$ and restores it at rate $r\bar F_k$, which gives the
last term. 
Because the target is a past configuration of the same process and
the observable is linear, no new correlation enters, and the hierarchy closes.
The quantity $\bar F_k$ is a {\it running average}, that is the mean of $F_k$ over the
whole history from the initial time to the present,
\begin{equation}\bar F_k(t)=t^{-1}\int_0^tF_k(s)ds,\end{equation} which is what the uniform choice of a past
time selects. Its equation is the product rule applied to that definition,
\begin{equation}
\frac{d\bar F_k}{dt}
=\frac{F_k(t)}{t}-\frac{1}{t^2}\int_0^tF_k(s)\,ds
=\frac{F_k-\bar F_k}{t}.
\label{eq:memaverageder}
\end{equation}
The running average therefore follows the instantaneous value with an effective
rate $1/t$, which decreases as time goes on, and this is the origin of the
algebraic relaxation.

The stationary solution of
Eqs.~\eqref{eq:memmaster} and~\eqref{eq:memaverage} has $\bar F_k=F_k$ and is
therefore the reset-free recursion of Sec.~\ref{sec:voids}, so that
\begin{equation}
V_k\to V_k^{\rm PB}=\frac{2^{k+1}k(k+3)}{(k+4)!}
\label{eq:memstationary}
\end{equation}
for every $r$, with $V_k^{\rm PB}$ the reset-free distribution for $b=1$. A reset that samples the past cannot change the stationary state,
because the target is itself a typical configuration of that state.

The approach to the stationary state is algebraic rather than exponential, due to the running average. To see this, let us linearise the reset-free hierarchy about its
fixed point. The deviations from the fixed point decompose into modes, one for
each block length, and the mode carried by the block of length $k$ relaxes with
the rate $\lambda_k$, so that without the reset its amplitude decays as
$e^{-\lambda_k t}$. The reset adds the term $r(\bar F_k-F_k)$ of
Eq.~\eqref{eq:memmaster}, and the running average of Eq.~\eqref{eq:memaverage}
turns that exponential decay into a power law. Write
$F_k-F_k^{\rm PB}=At^{-\theta_k}$ with $\theta_k<1$. The running average of the
same function is
\begin{equation}
\bar F_k-F_k^{\rm PB}
=\frac{1}{t}\int_0^tA\,s^{-\theta_k}ds
=A\,\frac{t^{-\theta_k}}{1-\theta_k},
\label{eq:memrunavg}
\end{equation}
so the average is larger than the deviation by the factor $1/(1-\theta_k)$.
Inserting both expressions into the linearised forms of
Eqs.~\eqref{eq:memmaster} and~\eqref{eq:memaverage} gives
\begin{equation}
-\theta_kA\,t^{-\theta_k-1}
=-\lambda_kA\,t^{-\theta_k}
+rA\Bigl(\frac{1}{1-\theta_k}-1\Bigr)t^{-\theta_k}.
\label{eq:memlinear}
\end{equation}
The left side is smaller than the right side by a factor $1/t$, so at leading
order the time derivative can be dropped, and
\begin{equation}
0=-\lambda_k+\frac{r\theta_k}{1-\theta_k}
\quad\Longrightarrow\quad
\theta_k=\frac{\lambda_k}{\lambda_k+r},
\label{eq:memexponent}
\end{equation}
so the exponent of each mode is its own rate divided by that rate plus $r$. Since
$\theta_k$ lies between $0$ and $1$, slower modes have smaller exponents and
therefore decay more slowly than faster ones, which is why the late-time
behaviour is dominated by the slowest mode. That mode is the density, because in
the cycle the density approaches its asymptote as
$\rho_0(s)=\rho_\infty(1-e^{-\lambda s})$ with $\lambda=2b+1$, and all the void
modes decay at least this fast. Hence
\begin{equation}
\rho(t)-\rho_\infty\propto t^{-\theta},\qquad
\theta=\frac{2b+1}{2b+1+r} .
\label{eq:memtheta}
\end{equation}
Increasing $r$ makes the approach slower, because repeated sampling of the past
prevents the exploration of new configurations.

\begin{figure*}[t]
\includegraphics[width=\textwidth]{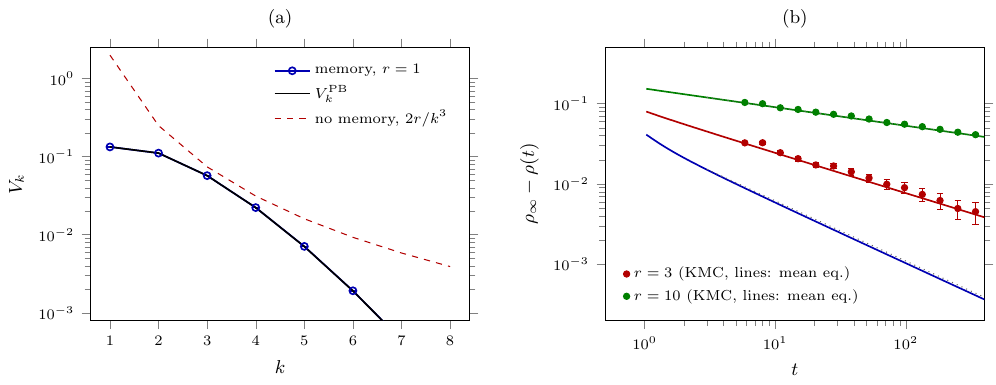}
\caption{\label{fig:memory}Resetting with memory. (a) The void density at late
times for the uniform-memory protocol with $r=1$ (symbols), compared with the
reset-free factorial law (solid line) and with the algebraic tail $2r/k^3$ of
the memoryless hunter (dashed line). The memory protocol reproduces the
reset-free distribution and shows no trace of the algebraic tail.
(b) The distance to the stationary density, $\rho_\infty-\rho(t)$, for $r=1$,
$3$ and $10$. Symbols are the simulation and full lines are the exact solution
of the mean equations \eqref{eq:memmaster} and~\eqref{eq:memaverage}. The dotted
segments have the slopes of Eq.~\eqref{eq:memtheta}, $3/4$ for $r=1$ and
$0.231$ for $r=10$. The larger the resetting rate, the slower the approach.}
\end{figure*}

Figure~\ref{fig:memory} compares Eqs.~\eqref{eq:memstationary}
and~\eqref{eq:memtheta} with the simulation. The late-time void distribution
follows the factorial law \eqref{eq:memstationary} and shows no trace of the
algebraic tail \eqref{eq:tail} that the memoryless hunter produces at the same
rate.

 A reset
to a fixed point that is not a typical configuration creates a new stationary
state with an algebraic gap distribution, whereas a reset to the flock's own
past leaves the stationary state intact and only makes the relaxation
algebraic. Memory is therefore not a mechanism for criticality in this model but
a mechanism for ultraslow relaxation. The dichotomy between gapped and
gapless relaxation that organizes Ref.~\cite{DKM26} applies here as well. The
pushy-bird process has a gap $2b+1$, so it reaches a stationary state, with the
algebraic approach \eqref{eq:memtheta}. A variant without a gap, such as the
aging phase of Sec.~\ref{sec:general}, would spread without bound instead.

\section{Nested hunters}\label{sec:nested}

The exact solvability of Sec.~\ref{sec:global} rests on the reset target being a
fixed point of the dynamics. It is natural to ask what survives when the reset
target is itself a fluctuating configuration. Nested stochastic resetting, in
which a chain of processes is reset to the instantaneous state of the process
below, has recently been shown to generate exact correlations between elements
that are arbitrarily far apart along the chain \cite{ABB25,BLA26}. Hierarchical
renewal of this kind also underlies avalanche models, where a slow drive
re-seeds the system from above while the fast local dynamics rebuilds it. Here
we consider the pushy-bird version of that construction, in which every level
copies the pattern of the level below instead of a fixed configuration.

\subsection{A chain of scares}

\begin{figure}[t]
\includegraphics[width=0.78\columnwidth]{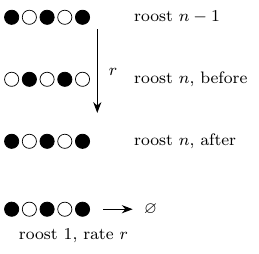}
\caption{\label{fig:nestscheme}Nested hunters. A strike on roost $n-1$
impresses its pattern on roost $n$, and the flock of the bottom roost is
dispersed into the empty configuration, Eq.~\eqref{eq:nestedmaster}. A roost is a
wire together with the flock that occupies it. Filled circles are birds and open
circles are empty sites.}
\end{figure}

Consider $M$ roosts, that is, $M$ wires of $L$ sites with periodic boundary
conditions, each holding its own flock, which evolves with the pushy-bird
dynamics of Sec.~\ref{sec:model}, and let each roost be watched by its own
hunter. At rate $r$ the hunter strikes the $(n-1)$-th roost, and the flock of the
$n$-th roost then takes up the pattern of the struck roost, while the birds
already there fly off (Fig.~\ref{fig:nestscheme}). The bottom roost has no roost below it and its hunter
simply empties it. The $M$ hunters strike independently, and between strikes
every roost evolves on its own. 
The hierarchy is therefore one of scares and not
of wires. A roost is only the carrier that makes a pattern well defined, and the
copying step cannot be replaced by a local rule, since a pattern can be
impressed only on another pattern. The copies are admissible configurations,
because the roost below carries one, so Eq.~\eqref{eq:rhoeq} holds in every
roost between strikes and a strike sets $\rho_n=\rho_{n-1}$ exactly.

What the hierarchy controls is not the geometry but the statistics of the age.
Let $\rho_n$ be the density of roost $n$ and $\sigma_n=\rho_n-\rho_\infty$, and
let $\tau_n$ be the time elapsed since the last strike read by roost $n$. Between strikes $\sigma_n$ decays as
$e^{-\lambda\tau_n}$, with $\lambda=2b+1$, hence
$\sigma_n(t)=e^{-\lambda\tau_n}\sigma_{n-1}(t-\tau_n)$. Iterating this relation
along the chain, and using that the strikes are independent Poisson processes so
that all the ages that appear are independent and exponentially distributed,
gives
\begin{equation}
\rho_n=\rho_\infty\bigl(1-e^{-\lambda S_n}\bigr),\qquad
S_n=\sum_{k=1}^{n}U_k ,
\label{eq:nestedrho}
\end{equation}
where the $U_k$ are independent exponential variables of rate $r$. The density of
the $n$-th roost is therefore a fixed function of the time of the $n$-th event of
a Poisson process, so its effective age $S_n$ is $\Gamma(n,r)$ distributed, and
\begin{align}
\avg{\rho_n}&=\rho_\infty\Bigl[1-\Bigl(1+\frac{\lambda}{r}\Bigr)^{-n}\Bigr],
\label{eq:nestedmean}\\
\mathrm{Var}(\rho_n)&=\rho_\infty^2\Bigl[\Bigl(1+\frac{2\lambda}{r}\Bigr)^{-n}
-\Bigl(1+\frac{\lambda}{r}\Bigr)^{-2n}\Bigr].
\label{eq:nestedvar}
\end{align}
The density grows monotonically along the chain towards $\rho_\infty$ and the
variance decays geometrically, with the ratio
$\mathrm{Var}(\rho_{n+1})/\mathrm{Var}(\rho_n)\to(1+2\lambda/r)^{-1}$ for large
$n$. The covariances $P_{n,m}\equiv\avg{\sigma_n\sigma_m}$ obey the discrete Laplace
equation
\begin{equation}
P_{n,m}=\frac{r}{2(\lambda+r)}\bigl(P_{n-1,m}+P_{n,m-1}\bigr)
\label{eq:nestedcov}
\end{equation}
for $1<n<m$, with the diagonal values
$P_{n,n}=\avg{\sigma_n^2}$ and the inhomogeneous boundary
\begin{equation}
P_{1,m}=\frac{r}{2(\lambda+r)}\bigl(P_{1,m-1}-\rho_\infty\avg{\sigma_m}\bigr).
\end{equation}
Equation~\eqref{eq:nestedcov} is solved by a harmonic average of the variances
along the diagonal, which is the same structure that appears in the random-walk
mapping of Ref.~\cite{ABB25}. Since the variances decay geometrically, so do the
covariances.

Equations~\eqref{eq:nestedmean} and~\eqref{eq:nestedvar} differ qualitatively
from the diffusive chain of Ref.~\cite{ABB25}, where the variance grows linearly
with $n$ and the correlations become longer ranged as $n$ increases. The
difference has a simple origin. The density of a roost relaxes deterministically
towards $\rho_\infty$, so a strike transfers the fluctuations of the roost below
and the relaxation between strikes damps them. Diffusion is a noise source at
every level, so in Ref.~\cite{ABB25} the fluctuations accumulate along the
chain. The relaxation of such a chain towards its steady state, and the way the
steady state propagates down it, have been characterized in Ref.~\cite{BLA26}.

\subsection{Void hierarchy and the shifted exponent}\label{sec:nestedtail}

We label the block probability and the void density of roost $n$ by
$F_k^{(n)}$ and $V_k^{(n)}$, and we set $F_k^{(0)}=V_k^{(0)}=0$ for a fictitious
roost below the bottom one, which is emptied instead of copied. 

The internal
dynamics of roost $n$ is the pushy-bird dynamics of Sec.~\ref{sec:model}, so the
first three terms of the equation below are those of Eq.~\eqref{eq:Fmaster}. The
copying is the new channel. At rate $r$ a strike on roost $n-1$ replaces the
configuration of roost $n$ by the present configuration of roost $n-1$. The
block of roost $n$ is destroyed by that replacement, which costs
$rF_k^{(n)}$, and it is restored with the probability that the block is present
in roost $n-1$ at the moment of the strike. The strikes are independent Poisson
events and do not depend on the configurations, so that probability is
$F_k^{(n-1)}$ and the gain is $rF_k^{(n-1)}$. Hence
\begin{align}
\frac{dF_k^{(n)}}{dt}&=-(k+2)F_k^{(n)}+\sum_{j\ge k-1}F_j^{(n)}+V_{k-1}^{(n)}\nonumber\\
&\qquad+r\bigl(F_k^{(n-1)}-F_k^{(n)}\bigr),
\label{eq:nestedmaster}
\end{align}
with $F_k^{(0)}=0$, and in the stationary state
\begin{equation}
(k+4+r)V_k^{(n)}=2F_{k-1}^{(n)}+rV_k^{(n-1)},\qquad V_k^{(0)}=0 .
\label{eq:nestedrec}
\end{equation}
Summing Eq.~\eqref{eq:nestedrec} over $k$ reproduces
Eq.~\eqref{eq:nestedmean}, since the left-hand side gives
$1+(2b+1+r)\rho_n$ and the source gives $r\rho_{n-1}$.

The tail is controlled by the generating function
$\Phi_n(z)=\sum_kV_k^{(n)}z^{k+4}$, which obeys
\begin{equation}
\Phi_n'(z)+\Bigl[\frac{r}{z}+\frac{2z}{1-z}\Bigr]\Phi_n(z)
=\frac{2\rho_nz^4}{1-z}+r\Phi_{n-1}(z).
\label{eq:nestedode}
\end{equation}
The singularity at $z=1$ controls the
tail, and the homogeneous solution $(1-z)^2e^{2z}z^{-r}$ is regular there, so the
nonanalytic part of $\Phi_n$ is generated entirely by the source. Writing
$z=1-u$ and inserting $\Phi_n=A_nu^{n+1}\ln u+\cdots$, the coefficient of
$u^n\ln u$ gives
\begin{equation}
(n-1)A_n=-rA_{n-1},\qquad A_1=-r,
\label{eq:nestedamp}
\end{equation}
whose solution is $A_n=(-1)^nr^n/(n-1)!$. Because
$[z^k](1-z)^m\ln(1-z)\simeq(-1)^{m+1}m!\,k^{-(m+1)}$ for $k\gg1$, this yields
\begin{equation}
V_k^{(n)}\simeq\frac{n(n+1)r^n}{k^{n+2}},\qquad
F_k^{(n)}\simeq\frac{nr^n}{k^{n+1}} .
\label{eq:nestedtail}
\end{equation}
For $n=1$ Eq.~\eqref{eq:nestedtail} reduces to Eq.~\eqref{eq:tail} with $b=1$, as
it must. Appendix~\ref{app:nested} contains the details.

Equation~\eqref{eq:nestedtail} shows that each level of the hierarchy raises the
gap exponent by one. It is the case $q=n-1$ of the rule \eqref{eq:agerule} with
$c=r^n/(n-1)!$, a consistency check on the generating-function result above, and
it shows that the exponent of a roost is fixed by the way in which its age
distribution vanishes at zero age. This is a statement about the hunters and not
about the carriers. The amplitude $n(n+1)r^n$ is independent of the interaction
range and of the relaxation rate, and it is reproduced by the rule as well.
Nesting therefore provides a discrete tuning of the exponent, from the value $3$
of the critical bottom roost to arbitrarily large values, in contrast with the
continuous tuning $3-a$ produced by heavy-tailed resetting in
Sec.~\ref{sec:general}. The mechanism is that a roost inherits the voids of the
roost below, but a $k$-void disappears as soon as a landing occurs inside it, so
the probability that it survives one strike is $r/(r+k)\simeq r/k$. Every level
therefore suppresses the tail by one further power of $k$. The divergence of the
second moment disappears above the bottom roost, since $\sum_kk^2V_k^{(n)}$
converges for $n\ge2$, so only the bottom roost is critical in the sense of
Eq.~\eqref{eq:k2}. The mean gap approaches the pushy-bird value from above, since
$\avg{k}_n=1/\rho_n-1\to2b$ as $n\to\infty$.

\begin{figure*}[t]
\includegraphics[width=\textwidth]{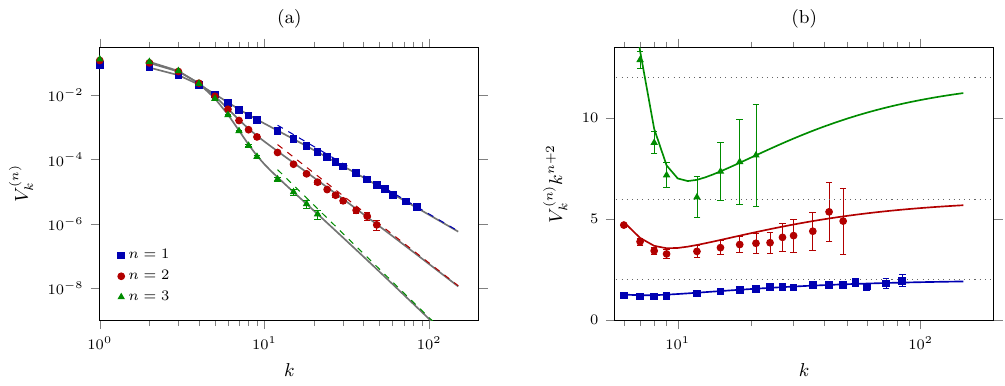}
\caption{\label{fig:nested}Nested hunters with three roosts, $b=1$ and $r=1$.
(a) The void densities of the three roosts. Symbols are the simulation and full
lines are the exact recursion \eqref{eq:nestedrec}. The dashed lines are the
asymptotes \eqref{eq:nestedtail}, $2r/k^3$, $6r^2/k^4$ and $12r^3/k^5$ from top
to bottom. Each level of the hierarchy steepens the tail by one power of $k$.
(b) The scaled void density $V_k^{(n)}k^{n+2}$. The plateaus $2$, $6$ and $12$
are approached from below at the largest measured $k$, and the deviations at
small $k$ are the corrections to the asymptotic law.}
\end{figure*}

Figure~\ref{fig:nested} compares
Eqs.~\eqref{eq:nestedmean}--\eqref{eq:nestedvar} and \eqref{eq:nestedtail} with a
simulation of three roosts with $L=2\times10^4$ sites, $b=1$ and $r=1$. The scaled void densities
$V_k^{(n)}k^{n+2}$ approach the plateau values $2$, $6$ and $12$ predicted by
Eq.~\eqref{eq:nestedtail}, and the exact recursion \eqref{eq:nestedrec}
reproduces the data at all measured $k$.

\section{Conclusion and discussion}\label{sec:discussion}

We have solved the pushy-bird model with a global resetting hunter exactly. The
key feature is that the reset target is the empty configuration, which makes the
process regenerative and closes the void hierarchy. The central result is that an
arbitrarily small resetting rate turns the factorial gap distribution into a
critical $k^{-3}$ law. The exponent is fixed by the balance between the linear
loss $k$ and the cumulative source $F_{k-1}$, while the amplitude is proportional
to the rate, so the hunter tunes the system to a critical line. The criticality is
that of the gap distribution alone. The stationary density is finite and no
correlation length diverges, and the scale-free object is the distribution of
void lengths over $1\ll k\ll L$, whose second moment diverges logarithmically.

The $k^{-3}$ law is not specific to Poissonian resetting. Any reset-time
distribution with a finite mean gives the same exponent with amplitude
$2/\bar T$, and the shape of the distribution affects only the crossover scale and
the subleading corrections. A divergent mean produces instead an aging phase with
a continuously tunable exponent $3-a$. In both cases the exponent is set by the
behaviour of the age density at zero age.

When the reset target is the pattern of a neighbouring roost the empty fixed point
is lost, yet the hierarchy stays closed and linear, driven by the roost below.
Each level raises the gap exponent by one, because the effective age is a sum of
$n$ exponential times and its density vanishes as $s^{n-1}$ at zero age.
Inheritance is therefore a second, discrete mechanism for tuning the exponent,
complementary to heavy tails. Unlike the diffusive chain of Ref.~\cite{ABB25},
where the variance grows along the chain, the deterministic relaxation of the
density damps the fluctuations here.

A hunter that returns the wire to a configuration from its own past leaves the
stationary state unchanged and only slows the relaxation, which becomes
algebraic. 

The distinction that organizes all of these results is whether the
reset target is a typical configuration of the stationary dynamics. The empty
wire and the pattern of a neighbouring roost are not typical, and both create new
stationary states with algebraic gaps, whereas the past of the wire is typical and
the reset is invisible in the steady state. Because the hunter acts globally, the
density is a deterministic function of the age, so the connected correlation
function also acquires a distance-independent part equal to the variance of the
density. This mean-field-like effect coexists with short-range local correlations
and disappears as $r\to0$. 

The variants of the resetting protocol that have been studied in the literature fall into
three classes, according to which feature of the exact solution they keep.
The first class  that changes only the timing of the resets keeps the empty target, so
Eq.~\eqref{eq:renewalgen} applies and the exponent stays $3$ with amplitude
$2/\bar T$ fixed by the mean. The second class that changes the target keeps the linear
structure, but adds a source term to the hierarchy, as in a strike that impresses
the pattern of a neighbouring roost \cite{ABB25} or a random rescaling of the
configuration \cite{Biroli24}, and whether the stationary state changes then
depends on whether the target is typical. Variants that abandon the global
character of the strike lose the closure, as in local hunting of single birds,
batch hunting of a fraction of a flock \cite{dBMS26b} or partial hunting in which
each bird is scared with a probability \cite{Olsen24}, because a bird scared
inside a void leaves two separate voids, so the gain channel becomes a two-sided
emptiness probability rather than a single $V_k$. The present solution covers
the first class and part of the second, and it does not cover the third. The
same classification organizes the diffusive literature, where L\'evy flights
\cite{Kusmierz14} and optically trapped colloids \cite{Tal20} provide the
anomalous and the experimental aspects of the problem. These further aspects are left for future investigations.

\begin{acknowledgments}
X.G. is supported by Yancheng Institute of Technology (xjr2024030).
\end{acknowledgments}

\appendix

\section{From the recursion to the generating function}\label{app:gf}

We derive Eq.~\eqref{eq:ode} from Eq.~\eqref{eq:recursion}. At index $k+1$ the
recursion reads
\begin{equation}
(k+5+r)\bigl(F_{k+1}-F_{k+2}\bigr)=2F_k .
\label{eq:appA1}
\end{equation}
Multiplying by $z^{k+4}$ and summing over $k\ge0$ gives
\begin{equation}
\sum_{k\ge0}(k+5+r)F_{k+1}z^{k+4}
-\sum_{k\ge0}(k+5+r)F_{k+2}z^{k+4}=2F(z).
\label{eq:appA2}
\end{equation}
With $F(z)=\sum_{k\ge0}F_kz^{k+4}$ one has
$zF'(z)=\sum_{k\ge0}(k+4)F_kz^{k+4}$. Shifting the summation index in the first
sum gives
\begin{align}
\sum_{k\ge0}&(k+5+r)F_{k+1}z^{k+4}
=z^{-1}\sum_{j\ge1}(j+4+r)F_jz^{j+4}\nonumber\\
&=z^{-1}\bigl[zF'+rF-(4+r)F_0z^4\bigr],
\label{eq:appA3}
\end{align}
where the two subtracted terms are the $j=0$ contribution. In the same way
\begin{align}
&\sum_{k\ge0}(k+5+r)F_{k+2}z^{k+4}
=z^{-2}\sum_{j\ge2}(j+3+r)F_jz^{j+4}\notag\\
&=z^{-2}\bigl[zF'+(r-1)F-(3+r)F_0z^4-(4+r)F_1z^5\bigr],
\label{eq:appA4}
\end{align}
where now $j=0$ and $j=1$ are removed. Substituting
Eqs.~\eqref{eq:appA3} and~\eqref{eq:appA4} into Eq.~\eqref{eq:appA2} and
multiplying by $z^2$ yields
\begin{align}
&(z^2-z)F'+(1-r+rz-2z^2)F\nonumber\\
&\qquad+(3+r)F_0z^4+(4+r)(F_1-F_0)z^5=0 .
\label{eq:appA5}
\end{align}
Since $F_1=F_0=\rho_r$ the last term vanishes, and with
$(3+r)\rho_r=1$ Eq.~\eqref{eq:appA5} becomes Eq.~\eqref{eq:ode}.

Equation~\eqref{eq:ode} is a first-order linear equation for $F$,
\begin{equation}
\begin{split}
&F'(z)+P(z)F(z)=-\frac{z^3}{1-z},\\
&P(z)=-2+\frac{r-1}{z}+\frac{1}{1-z},
\end{split}
\label{eq:appA6}
\end{equation}
where we divided by $z^2-z=-z(1-z)$ and used
$z^4/[z(1-z)]=z^3/(1-z)$. The integrating factor is
\begin{equation}
\mu(z)=\exp\int^zP(w)dw=\frac{z^{r-1}e^{-2z}}{1-z},
\label{eq:appA7}
\end{equation}
so that \begin{equation}F=(\mu^{-1})[C+\int\mu(-z^3/(1-z))dz].\end{equation} The integrand is
$-\mu z^3/(1-z)=-e^{-2z}z^{r+2}/(1-z)^2$, and the condition that $F$ be regular
at $z=0$ with $F\sim\rho_rz^4$ fixes $C=0$. This gives Eq.~\eqref{eq:Fz}.
At $r=0$ the substitution $w=1-u$ reduces the integral to a combination of
elementary functions and yields Eq.~\eqref{eq:Fz0}. 

\section{Singular analysis and asymptotic series}\label{app:tail}

\emph{Singular expansion.} Let $g(w)=e^{-2w}w^{r+2}$ and write
$g(w)=g(1)+g'(1)(w-1)+O((w-1)^2)$. Then
\begin{align}
&(1-z)\int_0^z\frac{g(w)}{(1-w)^2}dw\notag\\
=&(1-z)\Bigl\{g(1)\Bigl[\frac{1}{1-z}-1\Bigr]\notag\\
&\qquad+g'(1)\ln(1-z)+O\bigl((1-z)^2\ln(1-z)\bigr)\Bigr\}\notag\\
=&zg(1)+g'(1)(1-z)\ln(1-z)+O\bigl((1-z)^2\bigr),
\label{eq:appB1}
\end{align}
where we used $\int^z dw/(1-w)^2=1/(1-z)$ and
$\int^z dw/(1-w)=-\ln(1-z)$. Inserting Eq.~\eqref{eq:appB1} into
Eq.~\eqref{eq:Fz} and using $g(1)=e^{-2}$ and $g'(1)=re^{-2}$ gives
Eq.~\eqref{eq:Fsing}. 

\emph{Asymptotic series.} The correction terms of Eq.~\eqref{eq:tail} follow
from the recursion itself. Inserting the ansatz
\begin{equation}
F_k=r\sum_{j\ge2}\frac{f_j}{k^j},\qquad f_2=1,
\label{eq:appB2}
\end{equation}
into Eq.~\eqref{eq:recursion} written as $(k+4+r)(F_k-F_{k+1})=2F_{k-1}$, and
expanding in powers of $1/k$, one obtains at order $1/k^3$
\begin{equation}
f_3=-(1+2r),
\label{eq:appB3}
\end{equation}
at order $1/k^4$
\begin{equation}
f_4=7+3r+3r^2,
\label{eq:appB4}
\end{equation}
and so on. The resulting series is asymptotic. For $V_k=F_k-F_{k+1}$ this gives
\begin{equation}
V_k=\frac{2r}{k^3}\Bigl[1-\frac{3(1+r)}{k}
+\frac{38+24r+12r^2}{2k^2}+O\bigl(k^{-3}\bigr)\Bigr].
\label{eq:appB5}
\end{equation}

\section{Details of the density autocorrelation}\label{app:ac}

We evaluate the two terms of Eq.~\eqref{eq:acint} for
$\rho_0(A)=\rho_\infty(1-e^{-\lambda A})$ with $\lambda=2b+1$ and
$\rho_\infty=1/\lambda$. The stationary density is
\begin{equation}\rho_r=\int_0^\infty re^{-rA}\rho_0(A)dA=\rho_\infty\frac{\lambda}{r+\lambda}.\end{equation}
The no-hunt term is
\begin{align}
I_1&=e^{-rt}\int_0^\infty r e^{-rA}\rho_0(A)\rho_0(A+t)\,dA\notag\\
&=\rho_\infty^2e^{-rt}\Bigl[1-\frac{r(1+e^{-\lambda t})}{r+\lambda}
+\frac{re^{-\lambda t}}{r+2\lambda}\Bigr],
\label{eq:appC1}
\end{align}
and the term with a hunt at time $t-s$ is
\begin{align}
I_2&=\int_0^t r e^{-r(t-s)}\rho_r\rho_0(t-s)\,ds\notag\\
&=\rho_r\rho_\infty\Bigl[1-e^{-rt}
-\frac{r\bigl(1-e^{-(r+\lambda)t}\bigr)}{r+\lambda}\Bigr].
\label{eq:appC2}
\end{align}
Collecting the three time dependencies, the sum $I_1+I_2-\rho_r^2$ becomes
\begin{align}
I_1+I_2-\rho_r^2&=
\Bigl[\rho_\infty^2\frac{\lambda}{r+\lambda}-\rho_r\rho_\infty\Bigr]e^{-rt}\notag\\
&\quad-\rho_\infty^2\frac{r\lambda}{(r+\lambda)(r+2\lambda)}e^{-(r+\lambda)t}\notag\\
&\quad+\rho_r\rho_\infty\frac{\lambda}{r+\lambda}-\rho_r^2 .
\label{eq:appC3}
\end{align}
Since $\rho_r=\rho_\infty\lambda/(r+\lambda)$, the time-independent part and the
coefficient of $e^{-rt}$ vanish identically. Only the terms with
$e^{-(r+\lambda)t}$ survive, and their coefficient is
\begin{equation}
-\rho_\infty^2\frac{r\lambda}{(r+\lambda)(r+2\lambda)}
+\rho_r\rho_\infty\frac{r}{r+\lambda}
=\frac{r}{(r+\lambda)^2(r+2\lambda)},
\label{eq:appC4}
\end{equation}
where we used $\rho_\infty\lambda=1$. With $\lambda=2b+1=3$ this is
Eq.~\eqref{eq:autocorr}.

\section{Generating function and amplitudes for the nested hierarchy}\label{app:nested}

We derive Eq.~\eqref{eq:nestedode} from Eq.~\eqref{eq:nestedrec} and extract the
amplitude \eqref{eq:nestedtail}.

\emph{Generating function.} At index $k+1$ the recursion reads
\begin{equation}
(k+5+r)V_{k+1}^{(n)}=2F_k^{(n)}+rV_k^{(n-1)} .
\label{eq:appE1}
\end{equation}
Multiplying by $z^{k+4}$ and summing over $k\ge0$ gives
\begin{equation}
z^{-1}\bigl[z\Phi_n'(z)+r\Phi_n(z)\bigr]=2F_n(z)+r\Phi_{n-1}(z),
\label{eq:appE2}
\end{equation}
where we used $\sum_{j\ge0}(j+4+r)V_j^{(n)}z^{j+4}=z\Phi_n'+r\Phi_n$ and
$V_0^{(n)}=0$. Since $F_k^{(n)}=\sum_{j\ge k}V_j^{(n)}$ and
$\sum_{k=0}^{j}z^{k+4}=z^4(1-z^{j+1})/(1-z)$, the block generating function is
\begin{equation}
F_n(z)=\sum_kF_k^{(n)}z^{k+4}=\frac{\rho_nz^4-z\Phi_n(z)}{1-z}.
\label{eq:appE3}
\end{equation}
Inserting Eq.~\eqref{eq:appE3} into Eq.~\eqref{eq:appE2} and dividing by $z$
yields Eq.~\eqref{eq:nestedode}.

\emph{Singular part.} With $z=1-u$ one has $r/z+2z/(1-z)=2/u+r-2+O(u)$, so that
\begin{equation}
\frac{d\Phi_n}{du}=\Bigl[\frac{2}{u}+r-2+O(u)\Bigr]\Phi_n
-\frac{2\rho_n(1-u)^4}{u}-r\Phi_{n-1}.
\label{eq:appE4}
\end{equation}
The pole term $2\rho_n/u$ fixes the regular part of $\Phi_n$. A logarithm
appears at the order at which the expansion of the regular part resonates with
the double zero $u^2$ of the homogeneous solution. Writing
$\Phi_{n-1}=(\text{regular})+\alpha_{n-1}u^{n}\ln u$ and
$\Phi_n=(\text{regular})+\alpha_nu^{n+1}\ln u$, the coefficient of $u^n\ln u$ in
Eq.~\eqref{eq:appE4} gives
\begin{equation}
(n+1)\alpha_n=2\alpha_n+r\alpha_{n-1},
\label{eq:appE5}
\end{equation}
where the first term comes from the derivative and the second from the $2/u$
term. Hence $(n-1)\alpha_n=-r\alpha_{n-1}$, which is Eq.~\eqref{eq:nestedamp}.
For the bottom wire the source is the pole itself and the logarithm is generated
at order $u^2$. Comparing Eq.~\eqref{eq:Fz} with
$\Phi_1=(1-z)^{-1}(\rho_1z^4-zF_1)$ gives $\alpha_1=-r$, in agreement with
Eq.~\eqref{eq:nestedamp}.

\emph{Coefficients.} The Taylor coefficients of $(1-z)^m\ln(1-z)$ are
\begin{align}
[z^k](1-z)^m\ln(1-z)
&=-\sum_{j=0}^{\min(m,k)}\binom{m}{j}\frac{(-1)^j}{k-j}\nonumber\\
&\simeq(-1)^{m+1}\frac{m!}{k^{m+1}}
\label{eq:appE6}
\end{align}
for $k\gg1$, obtained by expanding $1/(k-j)$ in powers of $j/k$ and using
$\sum_j\binom{m}{j}(-1)^jj^r=0$ for $r<m$ together with
$\sum_j\binom{m}{j}(-1)^jj^m=(-1)^mm!$. Collecting the coefficient of
$u^{n+1}\ln u$ gives
\begin{equation}
V_k^{(n)}\simeq\alpha_n(-1)^{n+2}(n+1)!\,k^{-(n+2)}
=\frac{n(n+1)r^n}{k^{n+2}},
\label{eq:appE7}
\end{equation}
and summing over $k$ reproduces the second form in Eq.~\eqref{eq:nestedtail}.
We have verified Eqs.~\eqref{eq:appE5} and~\eqref{eq:appE6} symbolically and
Eq.~\eqref{eq:nestedtail} against the exact recursion for $n=1,\dots,4$ and
several values of $r$ and $b$.

\setlength{\bibsep}{0pt}

\end{document}